\documentclass[
reprint,
superscriptaddress,
longbibliography,
 amsmath,amssymb,
 aps,
]{revtex4-2}

\usepackage{graphicx}
\usepackage{dcolumn}
\usepackage{bm}
\usepackage{physics}
\usepackage{siunitx}
\usepackage{color}
\usepackage{amsmath}
\usepackage[colorlinks=true, allcolors=blue]{hyperref}
\newcommand{\doubleunderline}[1]{\underline{\underline{#1}}}

\graphicspath{ {./images/} }

\makeatletter
\def\maketitle{
\@author@finish
\title@column\titleblock@produce
\suppressfloats[t]}
\makeatother
\begin{document}

\preprint{APS/123-QED}

\title{Thin-film x-ray nanostructures with multiple resonant layers in resonant beam coupling geometry}
\author{Hanns Zimmermann}
\email{hanns.zimmermann@unibw.de}
\affiliation{Julius-Maximilians-Universit{\"a}t W{\"u}rzburg, Institute for Theoretical Physics and Astrophysics and W{\"u}rzburg-Dresden Cluster of Excellence ctd.qmat, Am Hubland, 97074 W{\"u}rzburg, Germany}
\affiliation{Forschungsinstitut Code, Universität der Bundeswehr, Carl-Wery-Str. 18, 81739 München, Germany}
\author{Adriana Pálffy}
\email{adriana.palffy-buss@uni-wuerzburg.de}
\affiliation{Julius-Maximilians-Universit{\"a}t W{\"u}rzburg, Institute for Theoretical Physics and Astrophysics and W{\"u}rzburg-Dresden Cluster of Excellence ctd.qmat, Am Hubland, 97074 W{\"u}rzburg, Germany}

\date{\today}

\begin{abstract}
The recently demonstrated resonant beam coupling to thin-film nanostructures with embedded layers of Mössbauer nuclei combines grazing-incidence illumination with x-ray waveguide light propagation. We develop a general theoretical formalism to model resonant beam coupling for nanostructures with an arbitrary number of layers of resonant Mössbauer nuclei and of supported waveguide modes. We consider several relevant examples for both symmetric and asymmetric layer structures. For  two symmetrically-positioned nuclear layers and several resonant modes, our results show that the resonant nuclear dynamics can be used to switch the outgoing signal between even- and odd-numbered modes. On the example of an asymmetric structure that displays electromagnetically induced transparency we demonstrate that the  resonant beam coupling response provides additional information as compared to the grazing incidence reflectivity and provides insight on the mode dynamics. These features can be used to design more complex interaction patterns and achieve improved control of x-ray quanta.

\end{abstract}

\maketitle

\section{Introduction}

X rays combine short wavelengths and high photon energies with large penetration depths and momentum transfer, offering unique opportunities for high-resolution probing of matter and access to electronic and nuclear resonances \cite{stoehr2023,Liao2014}. Harnessing these properties for coherent control of light–matter interactions, however, remains a considerable challenge. A promising avenue towards overcoming this limitation exploits the resonant interaction of x rays with Mössbauer nuclei. 
Their recoil-free absorption and emission, together with exceptionally narrow nuclear linewidths, lead to means of phase-coherent manipulation of their response ranging from mechanical phase modulations \cite{Ruby1960,Perlow1978,Helisto1991,Shvydko1992} to time-domain techniques \cite{Shvydko1991,Hastings1991,vanB1992,Heeg2021} and dynamical magnetic switching \cite{Shvydko1993,Shvydko1994,Shvydko1995}.

In the past decades, three geometries have proven to be particularly versatile for studying coherent interactions between x-ray photons and nuclear ensembles: nuclear forward scattering, nuclear Bragg reflection and grazing incidence reflectivity. In nuclear forward scattering (NFS), the resonant nuclei are embedded in a thick slab or foil which is illuminated in normal incidence and emits in forward direction. This geometry has enabled a number of experimental highlights such as the demonstration of electromagnetically induced transparency (EIT) \cite{Coussement2002}, magnetic switching \cite{Shvydko1996} and in combination with mechanical shifts,  pulse shaping \cite{Vagizov2014,Heeg2017,Heeg2021}. Nuclear Bragg reflection on crystals occurs when the incident x rays are incident at a Bragg angle  \cite{HannonBible1999}. It can be used to produce pure nuclear reflections where electronic scattering is forbidden, and to generate ultra-narrow secondary x-ray sources \cite{Gerdau1985,vanBuerck1987,Potapkin2012}.
In grazing incidence geometry, thin layers of resonant Mössbauer nuclei are embedded in thin-film nanostructures and excited in grazing incidence.  Such structures act as (lossy) x-ray cavities and the scattered field is then measured in reflectivity.
Experiments employing thin-film nanostructures with a single embedded layer of Mössbauer nuclei have demonstrated a variety of quantum-optical phenomena, including single-photon superradiance and the associated collective Lamb shift \cite{Rohlsberger2010}, spontaneously generated nuclear coherences \cite{Heeg2013Vacuum}, and subluminal propagation of x-ray pulses \cite{Heeg2015}. In nanostructures with two embedded nuclear layers, additional coupling and interference effects between the layers lead to 
 EIT \cite{emtransparency} or Rabi oscillations between the two nuclear ensembles \cite{haber2017rabi}. 

\begin{figure}
    \centering
    \includegraphics[width=\linewidth]{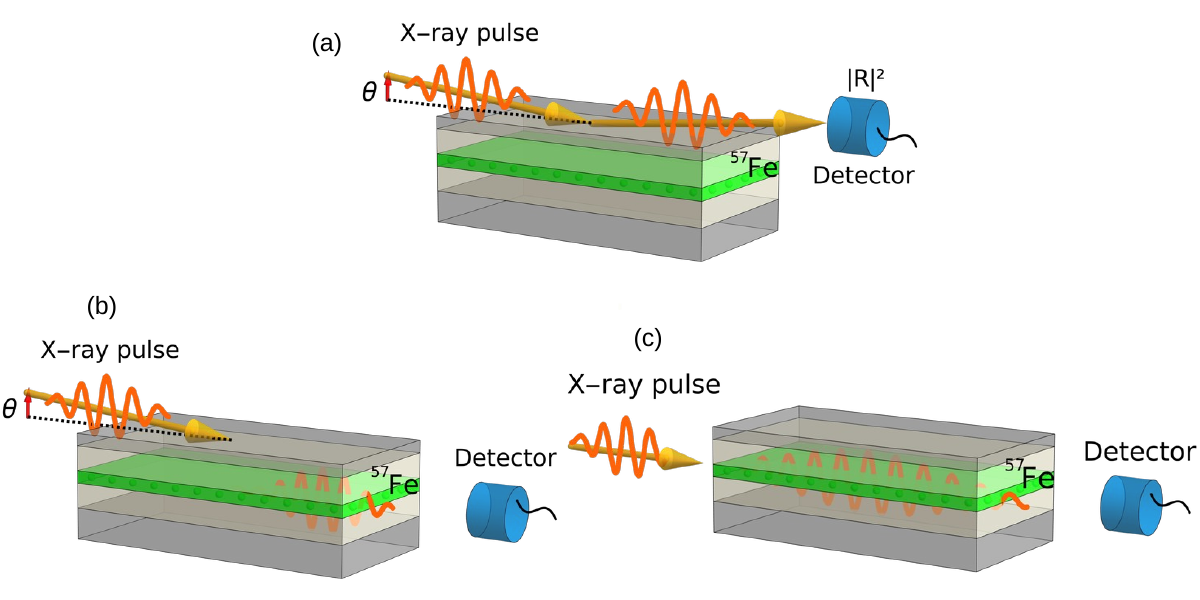}
    \caption{\label{fig:geometries} The three setup geometries for x-ray radiation incident on a thin-film nanostructure: (a) Grazing incidence with reflectivity detection. (b) Resonant beam coupling combines grazing incidence illumination with waveguide propagation and detection at the side of the nanostructure. (c) In front coupling, x-ray radiation illuminates the sample from the side, and the response is detected at the opposite end of the nanostructure. The top and bottom layers (darker gray) are made of a high-$Z$ material. The layer of resonant Mössbauer nuclei (green) in embedded in the guiding layer in the center which is  a low-$Z$ material. The wiggly lines are for illustration purposes only.}
\end{figure}

 Just recently, a new approach which allows the same type of nanostructures to be used in waveguide instead of cavity geometry was experimentally demonstrated \cite{FrontcouplingL}. The propagation of x rays along the layers as opposed to in reflectivity is observed. X rays can couple to the layered nanostructure acting as (leaky) waveguide either from the side, in so-called front coupling geometry (FC), or in grazing incidence, in resonant beam coupling (RBC), see illustration in Fig.~\ref{fig:geometries}. FC was used to perform an interferometric measurement of nuclear resonant phase shifts using a double waveguide with one layer of $^{57}$Fe nuclei \cite{Lohse2026}. The theoretical description for  RBC has been developed so far only for the  simplest example of just one single nuclear layer and a single-mode waveguide \cite{FrontcouplingL}. For FC, the theoretical formalism developed in Ref.~\cite{Andrejic2024} considers multi-mode waveguides, but again allows for just a single embedded layer of Mössbauer nuclei.
  Therefore, in their current state, both formalisms are unable to describe the dynamics of more complex structures with respect to the number of nuclear layers (or also involved waveguide modes in the case of RBC). This is a rather severe restriction: thin-film structures have often several guided modes, especially for structures with more than one resonant layers, and the latter are typically the ones featuring interesting quantum optical effects. 
 We remediate this shortcoming in a series of two back-to-back works which extend the existing formalisms to include both multiple layers of resonant nuclei and multiple waveguide modes. 

In this work we investigate theoretically the nuclear excitation dynamics of multiple layers of Mössbauer nuclei in an RBC geometry which involves also multiple guided modes of the waveguide. The FC geometry is the subject of a separate paper \cite{FC_us}. 
Starting from the initial approach in Ref. \cite{FrontcouplingL}, we derive a multi-dimensional equation of motion accounting for several nuclear layers and multiple involved waveguide modes. Thereby we employ the  real-space Green's function formalism which was recently introduced for x-ray waveguides \cite{Lohse2024,Andrejic2024}. We show that a semi-analytical solution can be obtained also for the general case of a multi-layer RBC system. Without loss of generality, we consider the 14.4 keV resonance in the $^{57}\mathrm{Fe}$ Mössbauer nucleus for our concrete examples.

We apply the new improved formalism to investigate a two-layer multi-mode structure where the nuclear layers are symmetrically positioned inside the mode fields.  The symmetry of this system leads to the emergence of two bright states which effectively separate the even- and odd-numbered modes via the nuclear dynamics. We show that by choosing the right angle of incidence, this enables us to switch the modes of the outgoing signal by detuning the incoming driving field. Furthermore, an asymmetric example reminding of the thin-film nanostructure used to demonstrate EIT is also considered and the RBC mode dynamics and response are investigated. Our results show that 
RBC provides additional information as compared to the grazing incidence reflectivity and provides insight on the mode dynamics. 

The paper is structured as followed. Section \ref{sec:theo_model} introduces the theoretical model and derives analytical expressions. These are specified for a symmetrical example with two layers of embedded Mössbauer nuclei in Sec.~\ref{sec:sym}, where also numerical results are presented and discussed. An example of asymmetric layering which displays in reflectivity EIT features is presented and discussed in Sec.~\ref{sec:asym}. Our findings and future perspectives are summarized in the concluding Sec.~\ref{sec:concl}.



\section{Theoretical Model \label{sec:theo_model}}

\subsection{Thin-Film X-Ray Cavities}
Thin-film x-ray cavities are nanostructures consisting of multiple nm-scale-thick layers of varying electron density, see Fig.~\ref{fig:geometries}. Thereby, the center consists of a guiding layer made of material with low electron density, i.e., low atomic number $Z$, surrounded by high $Z$ layers acting as mirrors. Inside the guiding layer, one can embed one or several layers of $^{57}\mathrm{Fe}$ nuclei, which have a M\"ossbauer magnetic-dipole transition between the ground state and the first excited state at $\SI{14.413}{keV}$. At grazing incidence, i.e., at mrad incidence angles, incoming x rays can couple evanescently to the cavity. The  reflection of the incident light is substantially suppressed
at particular resonant incidence angles, as the x-ray  radiation  couples into a resonant mode in the cavity. The latter  can drive  the nuclear transition in the  $^{57}\mathrm{Fe}$ layer, leading to repeated recoilless absorption and reemission of the resonant x-ray quanta. Due to the very narrow nuclear resonance, synchrotron radiation pulses have typically at most one resonant photon per pulse, so at most a single x-ray quantum is being rescattered.
Usually, the observable of choice for the grazing incidence geometry is the cavity reflectivity. That is, the squared ratio of the outgoing field created by electronic and nuclear scattering and the incident x-ray field measured in frequency or time domain. However, in Ref. \cite{FrontcouplingL}, it was demonstrated that the same geometry can be treated as a leaky waveguide as well where the profile of the outgoing field can be detected at the back end of the structure.

\subsection{Equation of Motion}
In the following, we employ a quantum optical model where the description of the nucleus-nucleus interaction is based on the classical electromagnetic Green's function. For simplicity, we will neglect the sublevels of the ground and excited state of $^{57}\mathrm{Fe}$ and describe each embedded nuclei as an effective two-level system with a single ground state $\ket{g}$ and a single excited state $\ket{e}$. We can then express the state of each nuclei via a single transition operator $\tilde{\sigma}^{i}_{ge}=\ket{g}\bra{e}$. For the scenario of a single resonant x-ray photon in the incoming pulse, the expectation value of the transition operator for the $i$th nuclei evolves according to
\begin{equation}
\label{GenTEOM}
    \dot{\sigma}^{i}_{\mathrm{ge}}(t)=-\frac{\Gamma_{0}}{2}\sigma_{\mathrm{ge}}^{i}(t)+\frac{1}{\hbar}\mathbf{m}^{*}\cdot \mathbf{B}^{+}(\mathbf{r}_{i},t),
\end{equation}
where $\Gamma_{0}$ denotes the spontaneous decay rate of the nuclear excited state and $\mathbf{m}$ is the magnetic dipole moment associated with the nuclear transition. The total magnetic field $\mathbf{B}$ consists of the incoming field caused by electronic scattering and the field emitted by the embedded nuclei $\mathbf{B}=\mathbf{B}_{\mathrm{in}}+\mathbf{B}_{\mathrm{nuc}}$. The nuclear field can be described via the magnetic Green's function $\mathbf{G}_{\mathrm{m}}(\mathbf{r},\mathbf{r}_{i},\omega+\omega_{0})$ and reads for the case of $N_{\mathrm{nuc}}$ embedded nuclei
\begin{eqnarray}
\label{GenBField}
    \mathbf{B}_{\mathrm{nuc}}(\mathbf{r},\omega)=&\mu_{o}&\left(\frac{\omega+\omega_{0}}{c}\right)^{2}\\
    &\times&\sum_{i=1}^{N_\mathrm{nuc}}\mathbf{G}_{\mathrm{m}}(\mathbf{r},\mathbf{r}_{i},\omega+\omega_{0})\cdot \mathbf{m}\sigma_{\mathrm{ge}}^{i}(\omega),\nonumber
\end{eqnarray}
where $\omega$ denotes the detuning between the frequency of the incoming x-ray pulse $\omega_{p}$ and the nuclear transition frequency $\omega_{0}$, $\omega=\omega_{p}-\omega_{0}$.
Transforming the time evolution of the nuclear transition amplitude in Eq. (\ref{GenTEOM}) into the rotating frame of the transition frequency and inserting the nuclear field (\ref{GenBField}) yields
\begin{eqnarray}
    \label{fourgenEOM}
    -\mathrm{i}\omega\sigma_{\mathrm{ge}}^{i}(\omega)= &-&\frac{\Gamma_{0}}{2}\sigma_{\mathrm{ge}}^{i}(\omega) +\mathrm{i}\Omega(\mathbf{r}_{i},\omega)\nonumber\\
    &+&\mathrm{i}\sum_{j\neq i}^{N_{\mathrm{nuc}}}g_{ij}(\omega+\omega_{0})\sigma_{\mathrm{ge}}^{j},
\end{eqnarray}
where $\Omega(\mathbf{r},\omega)=\mathbf{m}^{*}\cdot\mathbf{B}_{\mathrm{in}}^{+}(\mathbf{r},\omega)/\hbar$ is the Rabi frequency produced by the excitation pulse. 
The nucleus-nucleus interaction caused by the emitted field is accounted for via the coupling coefficients $g_{ij}$ which read
\begin{equation}
    g_{ij}(\omega)=\frac{\mu_{0}\omega^{2}}{\hbar c^{2}}\mathbf{m}^{*}\cdot \mathbf{G}_{\mathrm{m}}(\mathbf{r}_{i},\mathbf{r}_{j},\omega)\cdot \mathbf{m}.
\end{equation}
Until now, we have not specified where the embedded nuclei are positioned inside the structure. In the following, we assume that the waveguide contains a large number of nuclei distributed in $N$ amorphous thin layers at heights $z=z_{k}$, where $k$ denotes the layer index. Rewriting the sum in Eq. (\ref{fourgenEOM}) to include multiple layers yields
\begin{eqnarray}
    -\mathrm{i}\omega\sigma_{k_{i}}(\omega)=&-&\frac{\Gamma_{0}}{2}\sigma_{k_{i}}(\omega)+\mathrm{i}\Omega(\mathbf{r}_{k_{i}},\omega)\nonumber\\
    &+&\mathrm{i}\sum_{l=1}^{N}\sum_{\substack{j=1 \\ k_{i}\neq l_{j}}}^{N_{l}}g_{k_{i}l_{j}}(\omega+\omega_{0})\sigma_{l_{j}}(\omega),
\end{eqnarray}
where $\sigma_{k_{i}}$ denotes the transition operator of the $i$th nuclei inside the $k$th layer and $N_{l}$ is the total number of embedded nuclei inside the $l$th layer. We further assume that all nuclei are distributed homogeneously inside their respective layer, where $d_{l}$ denotes the layer thickness and $\rho_{l}$ the nuclear number density within the $l$th layer. Additionally, all nuclei inside the same layer experience approximately the same driving field such that $z_{k_{i}}\approx z_{k}$. Going to continuous variables $\sigma_{k_{i}}(\omega)\rightarrow\sigma_{k}(\omega)$ and integrating out the transversal dimensions $y$ and $z$, we obtain
\begin{eqnarray}
\label{ContEOM}
    -&&\mathrm{i}\omega \sigma_{k}(x,\omega)= -\frac{\Gamma_{0}}{2}\sigma_{k}(x,\omega)+\mathrm{i}\Omega_{k}(x,\omega) +\mathrm{i}\sum_{l=1}^{N}\rho_{l}d_{l}\nonumber\\
    &&\times\mathrm{p.v.}\int_{-L}^{0} \mathbf{g}_{kl}(x-x',\omega+\omega_{0})\sigma_{l}(x',\omega) dx',
\end{eqnarray}
with
\begin{equation}
\label{fourmultilayEOM}
    \mathbf{g}_{kl}(x-x',\omega)=\frac{\mu_{0}\omega^{2}}{\hbar c^{2}}\mathbf{m}^{*}\cdot\mathbf{G}_{\mathrm{m,2d}}(x-x',z_{k},z_{l},\omega)\cdot \mathbf{m},
\end{equation}
where $\mathbf{G}_{\mathrm{m,2d}}$ is the Green's function corresponding to a line source extended along $y$, $L$ is the length of the waveguide structure and we where used the transformation $\sum_{\substack{j=1 \\ k_{i}\neq l_{j}}}^{N_{l}}\rightarrow \rho_{l}\int d^{3}\mathbf{r'}_{l}$. We consider the principal value integral (p.v.). Following the approach in Ref. \cite{FrontcouplingL,Lohse2024} and expressing the Green's function as an expansion of its resonant and non-resonant modes yields
\begin{eqnarray}
\label{modeexpansion}
    \mathbf{G}_{\mathrm{m,2d}}(x-x',z,z',\omega)&\approx &\mathbf{1}_{\perp} \frac{\mathrm{i}}{\omega/c}\sum_{m=1}^{M}\frac{u_{m}(z)u_{m}(z')}{2\nu_{m}}\\
    &\times& e^{\mathrm{i}\omega|x-x'|\nu_{m}/c}+\mathrm{non-resonant},\nonumber
\end{eqnarray}
where $\mathbf{1}_{\perp}$ is the transversal unit tensor, $\nu_{m}$ is the effective refractive index (also-called mode index) of the respective resonant mode and $u_{m}(z)$ is the bi-normalized mode profile. Inserting the expansion from Eq. (\ref{modeexpansion}) into the equation of motion (\ref{ContEOM}) and neglecting the non-resonant modes due to their strong attenuation, we obtain
\begin{eqnarray}
\label{fourmultilaymodeEOM}
     &&\mathrm{i}\omega \sigma_{k}(x,\omega)= \frac{\Gamma_{0}}{2}\sigma_{k}(x,\omega)-\mathrm{i}\Omega_{k}(x,\omega)+\frac{\mu_{0}|\mathbf{m}|^{2}}{2\hbar}\frac{\omega+\omega_{0}}{c}\nonumber\\
     &&\times\sum_{l=1}^{N}\sum_{m=1}^{M}\rho_{l}\zeta_{m}^{kl}\int_{-L}^{0}dx' e^{\mathrm{i}(\omega+\omega_{0})|x-x'|\nu_{m}/c}\sigma_{l}(x',\omega),
\end{eqnarray}
with the Rabi frequency of the $k$th layer $\Omega_{k}(x,\omega)=\mathbf{m}^{*}\cdot \mathbf{B}^{+}(x,z_{k},\omega)$ and the inter-layer coupling via the $m$th mode  $\zeta_{m}^{kl}=d_{l}u_{m}(z_{k})u_{m}(z_{l})/\nu_{m}$. Neglecting the detuning in the prefactor since $\omega\ll\omega_{0}$ and making the forward-scattering approximation yields the final equation of motion
\begin{widetext}
\begin{equation}
\label{finalEOM}
     \mathrm{i}\omega \sigma_{k}(x,\omega)=\frac{\Gamma_{0}}{2}\sigma_{k}(x,\omega)-\mathrm{i}\Omega_{k}(x,\omega)+\sum_{l=1}^{N}\sum_{m=1}^{M}\frac{\rho_{l}\sigma_{\mathrm{res}}\Gamma_{0}\zeta_{m}^{kl}}{4}\int_{-L}^{0}dx' e^{\mathrm{i}\overline{k}_{m}(x-x')}\sigma_{l}(x',\omega),
\end{equation}
\end{widetext}
where the resonant cross section is defined by
\begin{equation}
    \sigma_{\mathrm{res}}=\frac{k_{0}\mu_{0}|\mathbf{m}|^{2}}{\hbar}\frac{2}{\gamma},
\end{equation}
with the vacuum wave vector $k_{0}=\omega_{0}/c$ and the detuned wave vector of the $m$th mode $\overline{k}_{m}=(\omega+\omega_{0})\nu_{m}/c$. The above equation of motion holds true for both front coupling as well as resonant beam coupling geometries, where the specific case is then decided by the form of the excitation pulses $\Omega_{k}(x,\omega)$.
We note here that this result was obtained considering an ensemble of nuclear two-level systems. For systems with hyperfine splitting, the expressions become more involved and typically numerical solutions are required.  

\subsection{General Solution for Multi-Mode Multi-Layer Cavities}
In the following, we will derive a general solution for the equation of motion in Eq.~(\ref{finalEOM}) for the grazing incidence geometry. For this case, the Rabi frequency for each nuclear layer can be written as
\begin{equation}
     \label{excpulse}
    \Omega_{k}(x,\omega)=\Omega_{0,k}e^{\mathrm{i}\overline{k}_{\mathrm{in}}x}\Pi(\omega),
\end{equation}
with the incidence angle $\theta_{\mathrm{in}}$ and the detuned incidence wave vector $\overline{k}_{\mathrm{in}}=(\omega+\omega_{0})\cos(\theta_{\mathrm{in}})/c$. We further assume that the pulse function of the incoming field $\Pi(\omega)$ does not depend on the position of the nuclear layers. As an Ansatz, we propose the following solution for the nuclear excitation amplitude of the $k$th nuclear layer
\begin{equation}
\label{gensol}
    \sigma_{k}(x,\omega)=\sum_{j=1}^{N}\beta_{kj}\Omega_{0,j} \Pi(\omega)e^{\mathrm{i}\overline{k}_{\mathrm{in}}x},
\end{equation}
which we can also express in the vector form for all layers
\begin{equation}
\label{gensolvec}
    \underline{\sigma}(x,\omega)=\doubleunderline{\beta}\underline{\Omega}\Pi(\omega)e^{\mathrm{i}\overline{k}_{\mathrm{in}}x},
\end{equation}
with  coefficient matrix $\doubleunderline{\beta}$ and vectors $\underline{\sigma}=(\sigma_{1},\dots,\sigma_{N})$ and $\underline{\Omega}_{0}=(\Omega_{0,1},\dots,\Omega_{0,N})$. Reorganizing the equation of motion (\ref{finalEOM}) and inserting the Rabi frequency for GI geometry (\ref{excpulse}) and the proposed general solution (\ref{gensol}) yields
\begin{eqnarray}
\label{GIEOM}
    -\Omega_{0,k}=&&(\omega+\mathrm{i}\Gamma_{0}/2)\sum_{j=1}^{N}\beta_{kj}\Omega_{0,j}\nonumber\\
    &-&\sum_{l=1}^{N}\sum_{m=1}^{M}\sum_{j=1}^{N}\eta_{kl}^{(m)}(\omega)\beta_{lj}\Omega_{0,j}.
\end{eqnarray}
with the inter-layer coupling matrix of the $m$th mode
\begin{equation}
\label{intsol}
    \eta_{kl}^{(m)}=\frac{\rho_{l}\sigma_{\mathrm{res}}\Gamma_{0}\zeta_{m}^{kl}}{4}\frac{1}{(\omega+\omega_{0})/c}\frac{1}{\nu_{m}-\cos(\theta_{\mathrm{in}})},
\end{equation}
where we assumed that the length of the waveguide $L$ is significantly larger then the off-resonance attenuation lengths of the contributing modes, such that we can extend the lower boundary of the integral in Eq. (\ref{finalEOM}) to $-\infty$.\\
Bringing Eq. (\ref{GIEOM}) into the vector notation, we obtain
\begin{equation}
    \doubleunderline{M}(\omega)\doubleunderline{\beta}\underline{\Omega}_{0}=-\underline{\Omega}_{0},
\end{equation}
with $\doubleunderline{M}(\omega)=[(\omega+\mathrm{i}\Gamma_{0}/2)\doubleunderline{I}-\doubleunderline{\eta}(\omega)]$
and the total coupling matrix $\doubleunderline{\eta}:=\sum_{m=1}^{M}\doubleunderline{\eta}^{(m)}(\omega)$. As long as the system matrix $\doubleunderline{M}(\omega)$ is invertible, the equation of motion can be solved and the general solution becomes
\begin{equation}
\label{gensolvecM}
    \underline{\sigma}(x,\omega)=\doubleunderline{M}^{-1}\underline{\Omega}\Pi(\omega)e^{\mathrm{i}\overline{k}_{\mathrm{in}}}.
\end{equation}
Note that even if some unfavorable system configuration exists, there can only be at most $N$ different values for $\omega$ for which the system matrix is singular and thus non-invertible. Thus, for most detuning and system configurations, the system matrix will be regular and the above solution is valid.

Using the above equation, it is now possible to numerically calculate the nuclear excitation amplitude for each nuclear layer. However, it is numerically advantageous and gives a better understanding of the underlying physics to look at the general solution in its eigenspace.
First, we redefine the total coupling matrix $\doubleunderline{\eta}$ to be
\begin{equation}
    (\doubleunderline{\eta})_{kl}=\frac{\rho_{l}d_{l}\sigma_{\mathrm{res}}\Gamma_{0}}{4}\frac{1}{(\omega+\omega_{0})/c}\sum_{m=1}^{M}\frac{u_{m}(z_{k})u_{m}(z_{l})}{\nu_{m}(\nu_{m}-\cos(\theta_{\mathrm{in}}))}.
\end{equation}
Thus, we can express the total coupling matrix as a product of two matrices
\begin{equation}
    \doubleunderline{\eta}=\doubleunderline{C}\cdot\doubleunderline{D}_{\rho},
\end{equation}
where $\doubleunderline{C}$ denotes the layer-coupling matrix
\begin{equation}
    (\doubleunderline{C})_{kl}=\frac{\sigma_{\mathrm{res}}\Gamma_{0}}{4}\frac{1}{(\omega+\omega_{0})/c}\sum_{m=1}^{M}\frac{u_{m}(z_{k})u_{m}(z_{l})}{\nu_{m}(\nu_{m}-\cos(\theta_{\mathrm{in}}))},
\end{equation}
and the diagonal nuclear-number matrix $\doubleunderline{D}_{\rho}$
\begin{equation}
    (\doubleunderline{D}_{\rho})_{kk}=d_{k}\rho_{k}. 
\end{equation}
Thereby, the layer-coupling matrix $\doubleunderline{C}$ is complex symmetric while the nuclear-number matrix $\doubleunderline{D}_{\rho}$ is real symmetric and positive definite since $d_{l}\rho_{l}>0\,\forall l$. Because the nuclear-number matrix is positive definite and therefore invertible, there exists the square root of this matrix $\doubleunderline{D}_{\rho}^{1/2}$ which is also invertible and reads $(\doubleunderline{D}_{\rho}^{1/2})_{ll}=\sqrt{d_{l}\rho_{l}}$.
By multiplying the total-coupling matrix $\doubleunderline{\eta}$ with $\doubleunderline{D}_{\rho}^{1/2}\,\cdot\, \doubleunderline{D}_{\rho}^{-1/2}$, we obtain
\begin{equation}
    \doubleunderline{D}_{\rho}^{1/2}\doubleunderline{\eta}\doubleunderline{D}_{\rho}^{-1/2}=\doubleunderline{D}_{\rho}^{1/2}\doubleunderline{C}\doubleunderline{D}_{\rho}\doubleunderline{D}_{\rho}^{-1/2}=\doubleunderline{D}_{\rho}^{1/2}\doubleunderline{C}\doubleunderline{D}_{\rho}^{1/2}.
\end{equation}
This is the definition of similarity meaning the total-coupling matrix $\doubleunderline{\eta}$ is similar to the matrix $\doubleunderline{D}_{\rho}^{1/2}\doubleunderline{C}\doubleunderline{D}_{\rho}^{1/2}$. It is obvious that this matrix is complex symmetric as well; therefore it is diagonalizable under the condition that there is no eigenvector which is also a quasi-null vector, meaning $\underline{u}^{\mathrm{T}}\underline{u}=0,\underline{u}\neq 0$.
Since both matrices are similar, this means that the total-coupling matrix $\doubleunderline{\eta}$ is also diagonalizable with the same eigenvalues.\\
Let $\doubleunderline{U}$ be the complex orthogonal transformation that diagonalizes the matrix $\doubleunderline{D}_{\rho}^{1/2}\doubleunderline{C}\doubleunderline{D}_{\rho}^{1/2}$, then
\begin{equation}
    \begin{split}
        \mathrm{diag}(\mu_{1},\dots,\mu_{N}) &= \doubleunderline{U}^{\mathrm{T}}\doubleunderline{D}_{\rho}^{1/2}\doubleunderline{C}\doubleunderline{D}_{\rho}^{1/2}\doubleunderline{U}\\
        &=\doubleunderline{U}^{\mathrm{T}}\doubleunderline{D}_{\rho}^{1/2}\doubleunderline{\eta}\doubleunderline{D}_{\rho}^{-1/2}\doubleunderline{U}\\
        &=\left(\doubleunderline{D}_{\rho}^{-1/2}\doubleunderline{U}\right)^{-1}\doubleunderline{\eta}\left(\doubleunderline{D}_{\rho}^{-1/2}\doubleunderline{U}\right)\\
        &=\doubleunderline{V}^{-1}\doubleunderline{\eta}\doubleunderline{V},
    \end{split}
\end{equation}
with the new transformation matrix $\doubleunderline{V}=\doubleunderline{D}_{\rho}^{-1/2}\doubleunderline{U}$ and the respective eigenvalues $\mu_{k}$. Note that in general the matrix $\doubleunderline{V}$ is neither orthogonal nor unitary.\\
Since the matrix $\doubleunderline{M}$ has the same eigenvectors just with a shifted eigenspectrum we can write it as
\begin{equation}
\label{DiagMMatrix}
    \doubleunderline{V}^{-1}\doubleunderline{M} \doubleunderline{V}=\mathrm{diag}\left((\omega+\mathrm{i}\Gamma_{0}/2)-\mu_{1},\dots,(\omega+\mathrm{i}\Gamma_{0}/2)-\mu_{N}\right).
\end{equation}
Using the diagonalization in Eq. (\ref{DiagMMatrix}) to calculate the inverse matrix in Eq. (\ref{gensolvecM}) we obtain the final expression for the $k$th eigenstate
\begin{equation}
\label{eigsol_gen}
    \Tilde{\sigma}_{k}(x,\omega)=-\frac{\Tilde{\Omega}_{0,k}}{\omega+\mathrm{i}\gamma/2-\mu_{k}(\omega)}\Pi(\omega)e^{\mathrm{i}\overline{k}_{\mathrm{in}}x},
\end{equation}
where $\Tilde{\sigma}_{k}$ and $\Tilde{\Omega}_{0,k}$ are the nuclear excitation amplitude and Rabi frequency of the $k$th eigenstate defined by $\underline{\Tilde{\sigma}}=\doubleunderline{V}^{-1}\underline{\sigma}$ and $\underline{\Tilde{\Omega}}=\doubleunderline{V}^{-1}\underline{\Omega}$.
When we compare the nuclear excitation amplitude of each eigenstate with the single-layer, single-mode solution from [Lohse], it is apparent that each eigenstate behaves like an effective single-layer, single-mode system. Thereby, the modulus squared of each excitation amplitude has the form of a Lorentzian centered at the real part of the eigenvalue. Therefore, the excitation amplitude of the nuclear layers will be a linear combination of Lorentzian functions.\\
As established, the observable of the RBC geometry is the outgoing field caused by the nuclear excitation measured at the back end of the waveguide structure. Starting from Eq. (\ref{GenBField}), we follow the same steps and approximations as for the nuclear excitation amplitude and obtain the following
\begin{eqnarray}
    \mathbf{B}_{\mathrm{nuc}}^{+}(x,z,\omega)=&\mathrm{i}&\frac{\mu_{0}}{2}\frac{\omega+\omega_{0}}{c}\sum_{l=1}^{N}\sum_{m=1}^{M}\rho_{l}d_{l}\frac{u_{m}(z)u_{m}(z_{l})}{\nu_{m}}\nonumber\\
    &\times&\mathbf{m}\int_{-L}^{x}dx' e^{\mathrm{i}\overline{k}_{m}(x-x')}\sigma_{l}(x',\omega).
\end{eqnarray}
Using the solution for the eigenstates of the excitation amplitude and evaluating the field at the end of the structure ($x=0$) yields the final expression
\begin{widetext}
\begin{equation}
\label{Mag_Field_Det}
    \mathbf{B}_{\mathrm{nuc}}^{+}(0,z,\omega)=-\frac{\mu_{0}\rho d}{2} \mathbf{m}\Pi(\omega)\sum_{l=1}^{N}\sum_{k=1}^{N}\frac{V_{lk}\Tilde{\Omega}_{0,k}}{\omega+\mathrm{i}\gamma/2-\mu_{k}}\sum_{m=1}^{M}\frac{u_{m}(z)u_{m}(z_{l})}{\nu_{m}}\frac{1}{\nu_{m}-\cos(\theta_{\mathrm{in}})}.
\end{equation}
\end{widetext}
The fraction $(\nu_{m}-\cos(\theta_{\mathrm{in}}))^{-1}$ in the above expression for the magnetic field, describes how the field couples into the supported modes of the waveguide structure. Thereby, the coupling to a specific mode is the strongest when the incidence angle equals the resonant angle of that mode where the resonant angle $\theta_{m}$ is defined by $\cos(\theta_{m})=\Re(\nu_{m})$.\\
In the following, we assume that the pulse function $\Pi(\omega)$ does not change significantly with the range of detuning in which we are interested. Therefore, we can forego the detuning-dependence of the pulse function $\Pi(\omega)\approx \Pi(0)$ and thus perform the inverse Fourier transformation for the nuclear excitation amplitude and magnetic field. This way, we obtain the time-dependent behaviour of the nuclear excitation amplitude
\begin{equation}
    \Tilde{\sigma}_{k}(x,t)=\mathrm{i}\Tilde{\Omega}_{k}\Pi(0)e^{\mathrm{i}k_{\mathrm{in}}x-(\gamma/2+\mathrm{i}\mu_{k})t_{\mathrm{ret}}}\theta(t_{\mathrm{ret}})
\end{equation}
and the magnetic field
\begin{eqnarray}
\label{MagFieldTime_gen}
    \mathbf{B}_{\mathrm{nuc}}^{+}(0,z,t)&=&\mathrm{i}\frac{\mu_{0}\rho d \Pi(0)}{2}\mathbf{m}\sum_{l=1}^{N}\sum_{k=1}^{N}\tilde{\Omega}_{k}U_{lk}e^{-(\gamma/2-\mathrm{i}\mu_{k})t_{\mathrm{ret}}}\nonumber\\
    &\times&\sum_{m=1}^{M}\frac{u_{m}(z)u_{m}(z_{l})}{\nu_{m}}\frac{1}{\nu_{m}-\cos(\theta_{\mathrm{in}})},
\end{eqnarray}
with retardation time $t_{\mathrm{ret}}=t-k_{\mathrm{in}}x/\omega_{0}$.\\

\subsection{Special Case: Identical Nuclear Layers}
So far, we have presented expressions describing the general case where all layers can have differing numbers of embedded nuclei. However, often one can be interested in the special case where all nuclear layers have roughly the same number of nuclei such that we can approximate $\rho_{k}d_{k}\simeq\rho_{l}d_{l},\quad \forall k,l\in\{1,\dots,N\}$.
The overall form of the solutions presented in Eqs. (\ref{eigsol_gen}) - (\ref{MagFieldTime_gen}) does not change for the special case of identical layers. However, the construction of the transformation matrix will be significantly easier for the case of identical nuclear layers.
For this system, every coupling matrix $\doubleunderline{\eta}^{(m)}$ is complex symmetric and thus the total coupling matrix $\doubleunderline{\eta}$ and system matrix $\doubleunderline{M}$ are complex symmetric as well. Therefore, under the condition that no eigenvector of $\doubleunderline{\eta}$ is a quasi-null vector, we can diagonalize the matrix via an orthogonal transformation
\begin{equation}
    \doubleunderline{U}^{\mathrm{T}}\doubleunderline{\eta} \doubleunderline{U}=\mathrm{diag}(\mu_{1},\dots,\mu_{N}),
\end{equation}
where $\mu_{k}$ is the $k$th eigenvalue of $\doubleunderline{\eta}$ and $\doubleunderline{U}$ is the complex orthogonal matrix containing the eigenvectors renormalized to the real inner product. Note that the usual procedure for diagonalizing non-hermitian matrices known from bi-orthogonal quantum mechanics will lead to exactly the same result.

From here, we can follow the same steps as in the general case. Thus, the excitation amplitude of the $k$th eigenstate takes the form
\begin{equation}
\label{eigsol}
    \Tilde{\sigma}_{k}(x,\omega)=-\frac{\Tilde{\Omega}_{0,k}}{\omega+\mathrm{i}\gamma/2-\mu_{k}(\omega)}\Pi(\omega)e^{\mathrm{i}\overline{k}_{\mathrm{in}}x},
\end{equation}
with the nuclear excitation amplitude $\underline{\Tilde{\sigma}}=\doubleunderline{U}^{\mathrm{T}}\underline{\sigma}$ and the Rabi frequency of the $k$th eigenstate $\underline{\Tilde{\Omega}}=\doubleunderline{U}^{\mathrm{T}}\underline{\Omega}$.
The respective outgoing magnetic field at the end of the waveguide reads
\begin{eqnarray}
\label{Mag_Field_Det}
    \mathbf{B}_{\mathrm{nuc}}^{+}(0,z,\omega)&=&-\frac{\mu_{0}\rho d}{2} \mathbf{m}\Pi(\omega)\sum_{l=1}^{N}\sum_{k=1}^{N}\frac{U_{lk}\Tilde{\Omega}_{0,k}}{\omega+\mathrm{i}\gamma/2-\mu_{k}}\nonumber\\
    &\times&\sum_{m=1}^{M}\frac{u_{m}(z)u_{m}(z_{l})}{\nu_{m}}\frac{1}{\nu_{m}-\cos(\theta_{\mathrm{in}})}.
\end{eqnarray}
Under the same assumptions and conditions as in the general case, the time-dependent behaviour of  the nuclear excitation amplitude and resulting magnetic field yield
\begin{equation}
    \Tilde{\sigma}_{k}(x,t)=\mathrm{i}\Tilde{\Omega}_{k}\Pi(0)e^{\mathrm{i}k_{\mathrm{in}}x-(\gamma/2+\mathrm{i}\mu_{k})t_{\mathrm{ret}}}\theta(t_{\mathrm{ret}})\, ,
\end{equation}
and, respectively,
\begin{eqnarray}
    \mathbf{B}_{\mathrm{nuc}}^{+}(0,z,t)=&\mathrm{i}&\frac{\mu_{0}\rho d \Pi(0)}{2}\mathbf{m}\sum_{l=1}^{N}\sum_{k=1}^{N}\Tilde{\Omega}_{k}U_{lk}e^{-(\gamma/2-\mathrm{i}\mu_{k})t_{\mathrm{ret}}}\nonumber\\
    &\times&\sum_{m=1}^{M}\frac{u_{m}(z)u_{m}(z_{l})}{\nu_{m}}\frac{1}{\nu_{m}-\cos(\theta_{\mathrm{in}})}\, .
\end{eqnarray}

\section{Symmetrical Positioning of Two  Identical Layers \label{sec:sym}}
In this Section we consider  the special case where we symmetrically embed two equally-sized layers of Mössbauer nuclei (equal in layer thickness and density) in the guided layer of the nanostructure. By symmetrical embedding we mean that we position the layers symmetrically to the vertical line through the center of the cavity. Modes with odd index are symmetrical with regards to that line while even modes are anti-symmetrical.\\
We proceed to show how the nuclear exciation dynamics of this special case can be used to switch between two modes using the detuning of the incoming field instead of the incidence angle.

\subsection{Analytical Solution}
Let $z_{1}$ and $z_2$ be the positions of the symmetrically placed nuclear layers such that
\begin{equation}
    u_{m}(z_{1})=(-1)^{m-1}u_{m}(z_{2}),
\end{equation}
and thus
\begin{equation}
    \zeta_{m}^{11}=\zeta_{m}^{22}=(-1)^{m-1}\zeta_{m}^{12}=(-1)^{m-1}\zeta_{m}^{21},
\end{equation}
where $m$ is the order of the mode. The coupling matrix for each mode then reads
\begin{equation}
    \doubleunderline{\eta}^{(m)}=\eta_{11}^{(m)}\begin{pmatrix}
        1 & (-1)^{m-1}\\
        (-1)^{m-1} & 1
    \end{pmatrix}
\end{equation}
which are still technically complex symmetric matrices. However, the matrices just have the form of real symmetric matrices just with an additional complex prefactor. Therefore, the eigenvectors are purely real and we can avoid the usual quasi-nullvector problem that can occur in the general case of complex symmetric matrices. Additionally, the coupling matrices commute $\doubleunderline{\eta}^{(m)}\cdot\doubleunderline{\eta}^{(n)}=\doubleunderline{\eta}^{(n)}\cdot\doubleunderline{\eta}^{(m)}$, and thus the coupling matrices for all modes have the same eigenvectors and can be diagonalized simultaneously. 
The property of matrix commutation and thus simultaneous diagonalization require perfect symmetry of the system. This not only includes the layer positions but also requires that the layers are equal in thickness and density.

For odd modes, the matrices have the eigenvalues $\lambda_{1}^{(2n-1)}=0$ and $\lambda_{2}^{(2n-1)}=2\eta_{11}^{(2n-1)}$ with the corresponding eigenvectors $\underline{v}_{1}^{(2n-1)}=(-1,1)/\sqrt{2}$ and $\underline{v}_{2}^{(2n-1)}=(1,1)/\sqrt{2}$. The coupling matrices for even modes have the same eigenvalues with swapped eigenvectors, $\lambda_{1}^{(2n)}=2\eta_{11}^{(2n)}$ and $\lambda_{2}^{(2n)}=0$ with $\underline{v}_{1}^{(2n)}=(-1,1)/\sqrt{2}$ and $\underline{v}_{2}^{(2n)}=(1,1)/\sqrt{2}$. There exists an orthogonal transformation $\doubleunderline{V}$ that simultaneously diagonalizes all coupling matrices
\begin{equation}
    \begin{split}
    \doubleunderline{V}^{T}\doubleunderline{\eta}^{(2n-1)}\doubleunderline{V}&=\begin{pmatrix}
        0 & 0\\
        0 & 2\eta_{11}^{(2n-1)}
    \end{pmatrix}\\
    \doubleunderline{V}^{T}\doubleunderline{\eta}^{(2n)}\doubleunderline{V}&=\begin{pmatrix}
        2\eta_{11}^{(2n)} & 0\\
        0 & 0
    \end{pmatrix}
    \end{split}
\end{equation}
with the orthogonal matrix
\begin{equation}
    \doubleunderline{V}=\frac{1}{\sqrt{2}}\begin{pmatrix}
        -1 & 1\\
        1 & 1
    \end{pmatrix}.
\end{equation}
We can calculate the nuclear excitation amplitudes according to Eq. (\ref{gensolvecM})
\begin{equation}
\label{Spec_Case_Gen_Sol}
    \begin{pmatrix}
        \sigma_{1}(x,\omega)\\
        \sigma_{2}(x,\omega)
    \end{pmatrix}=\doubleunderline{M}^{-1}\begin{pmatrix}
        \Omega_{0,1}\\
        \Omega_{0,2}
    \end{pmatrix}\Pi(\omega)e^{\mathrm{i}\tilde{k}_{\mathrm{in}}x}
\end{equation}
with $\doubleunderline{M}(\omega)=[(\omega+\mathrm{i}\Gamma_{0}/2)\doubleunderline{I}-\sum_{m=1}^{M}\doubleunderline{\eta}^{(m)}]$. Inserting $\doubleunderline{M}^{-1}=\doubleunderline{V}\doubleunderline{D}^{-1}\doubleunderline{V}^{\mathrm{T}}$ into Eq. (\ref{Spec_Case_Gen_Sol}) and transforming $\sigma$ and $\Omega_{0}$ into the same eigenbasis then yields
\begin{equation}
    \begin{split}
        \tilde{\sigma}_{1}(x,\omega)&=\frac{\tilde{\Omega}_{0,1}\Pi(\omega)e^{\mathrm{i}\tilde{k}_{\mathrm{in}}x}}{(\omega+\mathrm{i}\Gamma_{0}/2)-\sum_{m=1}^{M/2}2\eta_{11}^{(2m)}}\\
        \tilde{\sigma}_{2}(x,\omega)&=\frac{\tilde{\Omega}_{0,2}\Pi(\omega)e^{\mathrm{i}\tilde{k}_{\mathrm{in}}x}}{(\omega+\mathrm{i}\Gamma_{0}/2)-\sum_{m=1}^{M/2}2\eta_{11}^{(2m-1)}}\\
    \end{split}
\end{equation}
where $\underline{\tilde{\sigma}}=\doubleunderline{V}^{T}\underline{\sigma}$ and $\underline{\tilde{\Omega}}_{0}=\doubleunderline{V}^{T}\underline{\Omega}_{0}$ are the nuclear excitation amplitudes and Rabi frequencies of the eigenstates. The total Rabi frequency can be expressed in terms of the individual modes
\begin{equation}
    \Omega_{0,k}=\sum_{m=1}^{M}\Omega_{0,k}^{(m)},
\end{equation}
where the Rabi frequencies for the odd and even modes fulfill the same relations as the mode profiles. Thus the Rabi frequencies of the eigenstates can be written as
\begin{equation}
    \begin{pmatrix}
        \tilde{\Omega}_{0,1}\\
        \tilde{\Omega}_{0,2}
    \end{pmatrix}=\frac{1}{\sqrt{2}}\begin{pmatrix}
        \Omega_{0,2}-\Omega_{0,1}\\
        \Omega_{0,1}+\Omega_{0,2}
    \end{pmatrix}=\frac{1}{\sqrt{2}}\begin{pmatrix}
        -\sum_{m=1}^{M/2}2\Omega_{0,1}^{(2m)}\\
        \sum_{m=1}^{M/2}2\Omega_{0,1}^{(2m-1)}
    \end{pmatrix}.
\end{equation}
With the above expressions, the solution for the nuclear excitation amplitude takes its final form
\begin{align}
\label{speccas_amp_det}
        \tilde{\sigma}_{1}&=-\frac{(\sum_{m=1}^{M/2}\sqrt{2}\Omega_{0,1}^{(2m)})\Pi(\omega)e^{\mathrm{i}\tilde{k}_{\mathrm{in}}x}}{(\omega+\mathrm{i}\Gamma_{0}/2)-\sum_{m=1}^{M/2}2\eta_{11}^{(2m)}}\\
        \tilde{\sigma}_{2}&=\frac{(\sum_{m=1}^{M/2}\sqrt{2}\Omega_{0,1}^{(2m-1)})\Pi(\omega)e^{\mathrm{i}\tilde{k}_{\mathrm{in}}x}}{(\omega+\mathrm{i}\Gamma_{0}/2)-\sum_{m=1}^{M/2}2\eta_{11}^{(2m-1)}}\nonumber
\end{align}
where the solutions for the nuclear excitation amplitude in the nuclear layer basis is given by
\begin{equation}
    \begin{split}
        \sigma_{1}&=\frac{1}{\sqrt{2}}(\tilde{\sigma}_{2}-\tilde{\sigma}_{1})\\
        \sigma_{2}&=\frac{1}{\sqrt{2}}(\tilde{\sigma}_{1}+\tilde{\sigma}_{2}).
    \end{split}
\end{equation}
The first eigenstate $\tilde{\sigma}_{1}$ describes a \emph{bright} state with regards to even modes and a \emph{dark} state for odd modes. For the second eigenstate $\tilde{\sigma}_{2}$ it is the other way around. This means, that the first eigenstate can only be excited by the even modes while the second eigenstate is excited by the odd modes. Under the same assumptions as in the general case discussed before, we obtain the time-dependent behaviour of the eigenstates via inverse Fourier transformation
\begin{widetext}
\begin{equation}
\label{nuc_exc_eig_time}
    \begin{split}
        \tilde{\sigma}_{1}(x,t)&=\mathrm{i}\left(\sum_{m=1}^{M/2}\sqrt{2}\Omega_{0,1}^{(2m)}\right)\Pi(\omega_{0})e^{\mathrm{i}k_{\mathrm{in}}x-(\Gamma_{0}/2+2\mathrm{i}\sum_{n=1}^{M/2}\eta_{11}^{(2n)})t_{\mathrm{ret}}}\Theta(t_{\mathrm{ret}})\, ,\\
        \tilde{\sigma}_{2}(x,t)&=-\mathrm{i}\left(\sum_{m=1}^{M/2}\sqrt{2}\Omega_{0,1}^{(2m-1)}\right)\Pi(\omega_{0})e^{\mathrm{i}k_{\mathrm{in}}x-(\Gamma_{0}/2+2\mathrm{i}\sum_{n=1}^{M/2}\eta_{11}^{(2n-1)})t_{\mathrm{ret}}}\Theta(t_{\mathrm{ret}})\, .
    \end{split}
\end{equation}
\end{widetext}
Inserting the expressions for the nuclear excitation amplitude into the equation for the magnetic field in Eq. (\ref{Mag_Field_Det}) yields
\begin{widetext}
\begin{equation}
    \begin{split}
        B_{\mathrm{nuc}}(0,z,\omega)&=\frac{\mu_{0}\rho d \Pi(\omega)\mathbf{m}}{\omega+\mathrm{i}\Gamma_{0}/2-\sum_{l=1}^{M/2}2\eta_{11}^{(2l-1)}}\left(\sum_{l=1}^{M/2}\Omega_{0,1}^{(2l-1)}\right)\sum_{m=1}^{M/2}\frac{u_{2m-1}(z)u_{2m-1}(z_{1})}{\nu_{2m-1}}\frac{1}{\cos(\theta_{\mathrm{in}})-\nu_{2m-1}}\\
        &+\frac{\mu_{0}\rho d \Pi(\omega)\mathbf{m}}{\omega+\mathrm{i}\Gamma_{0}/2-\sum_{l=1}^{M/2}2\eta_{11}^{(2l)}}\left(\sum_{l=1}^{M/2}\Omega_{0,1}^{(2l)}\right)\sum_{m=1}^{M/2}\frac{u_{2m}(z)u_{2m}(z_{1})}{\nu_{2m}}\frac{1}{\cos(\theta_{\mathrm{in}})-\nu_{2m}},
    \end{split}
\end{equation}
\end{widetext}
and for the time-dependent field we obtain
\begin{widetext}
\begin{equation}
    \begin{split}
        B_{\mathrm{nuc}}(0,z,t)=&-\mathrm{i}\mu_{0}\rho d\Pi(\omega_{0})\mathbf{m}\left( \sum_{l=1}^{M/2}\Omega_{0,1}^{(2l-1)}\right)e^{-(\Gamma_{0}/2+2\mathrm{i}\sum_{l=1}^{M/2}\eta_{11}^{(2l-1)})t_{\mathrm{ret}}}\sum_{m=1}^{M/2}\frac{u_{2m-1}(z)u_{2m-1}(z_{1})}{\nu_{2m-1}}\frac{\Theta(t_{\mathrm{ret}})}{\cos(\theta_{\mathrm{in}})-\nu_{2m-1}}\\
        &-\mathrm{i}\mu_{0}\rho d\Pi(\omega_{0})\mathbf{m}\left( \sum_{l=1}^{M/2}\Omega_{0,1}^{(2l)}\right)e^{-(\Gamma_{0}/2+2\mathrm{i}\sum_{l=1}^{M/2}\eta_{11}^{(2l)})t_{\mathrm{ret}}}\sum_{m=1}^{M/2}\frac{u_{2m}(z)u_{2m}(z_{1})}{\nu_{2m}}\frac{\Theta(t_{\mathrm{ret}})}{\cos(\theta_{\mathrm{in}})-\nu_{2m}}.
    \end{split}
\end{equation}
\end{widetext}
The expressions for the magnetic field show that the field consists mainly of two contributions: the field coming from the bright state of the even modes and the bright state of the odd modes. 
In turn, how much each mode contributes to the total magnetic field depends on two factors: how well the bright states couple into their respective modes and how likely the excitation of the bright states are.
The first factor mainly depends on the incidence angle of the driving field. There, the contribution of a specific mode is at its maximum once the incidence angle equals the resonance angle of the mode. 
The probability for the excitation of a specific bright state depends on the position of the nuclear layers inside the mode fields which in turn determines the strength of the inter-layer coupling as well as the Rabi frequency. For the case of the detuning-dependent magnetic field, the contribution of a specific bright state to the outgoing field reaches its maximum once the detuning equals the real part of the respective eigenvalue. If a cavity can be constructed in such a way that the eigenvalues of both bright states are well separated, then the detuning can be used to select between both eigenstates.

\subsection{Numerical Results}
We now proceed to demonstrate the special case for two different thin-film cavity structures with two embedded nuclear layers. In both structures, we demonstrate how the symmetrically-positioned layers driven at an off-resonant angle can enable mode switching between odd and even modes. The mode profiles for the cavity structures were computed via the xwglib software \cite{Lohse2024} and normalized to the wavelength of the nuclear transition, $\lambda_{\mathrm{Fe}}=\SI{0.86}{\AA}$.

These cavities mostly support leaky modes that do not converge outside the structure. Therefore, the mode profiles are not suitable to express the driving field which is needed for the Rabi frequencies and that originates from a source outside the cavity. Instead, we calculate the incoming field in the same fashion as in the usual grazing-incidence geometries \cite{Kong2020, Lohse2024}.

\subsubsection{First-Second Mode Filter \label {subsec:1st_filter}}
For the first structure we consider the layer setup ($\SI{3}{nm}$ Pt)/($\SI{12}{nm}$ $\mathrm{B_{4}C}$)/($\SI{1}{nm}$ $^{57}\mathrm{Fe}$)/($\SI{14}{nm}$ $\mathrm{B_{4}C}$)/($\SI{1}{nm}$ $^{57}\mathrm{Fe}$)/($\SI{12}{nm}$ $\mathrm{B_{4}C}$)/($\SI{3}{nm}$ Pt), where we assume that the structure is completely surrounded by air with no super- or substrate. This is to ensure that the entire structure and therefore the mode fields are perfectly symmetrical.
The substrate would cause an asymmetry in the mode fields which would invalidate the assumptions behind the analytical expressions for the special case of two symmetrically-positioned layers.  

We have checked numerically that a standard substrate like silicon has only minimal influence on the presented results. Its presence leads to small differences between the general solution in Eq. (\ref{eigsol}) and the specific solution for the special case in Eq. (\ref{speccas_amp_det}). These differences only slightly affect the amplitudes of the outgoing fields but have no impact on the overall dynamics of the system. Furthermore, the same can be stated for every small asymmetry that can be added to the system, either by changing the positioning, the density or the thickness of one or both nuclear layers. 

\begin{figure*}
\centering
    \includegraphics[width=0.31\linewidth]{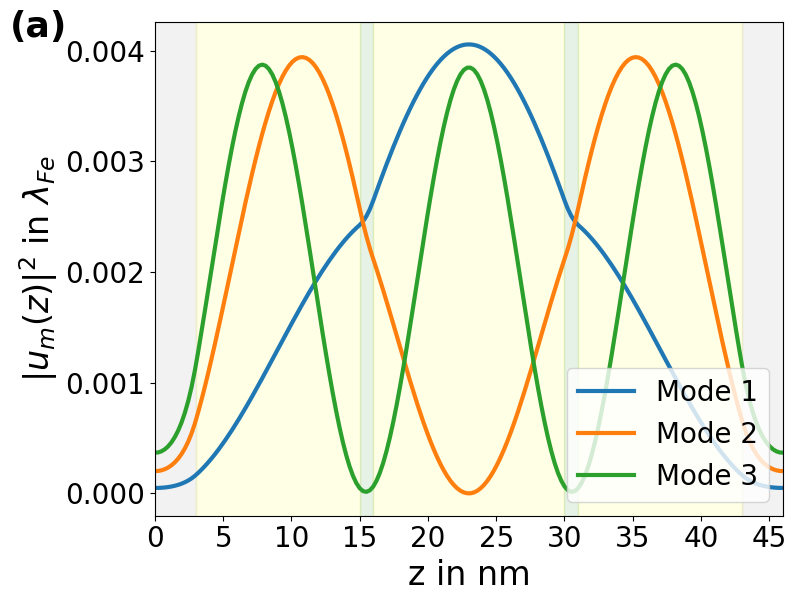}
    \includegraphics[width=0.31\linewidth]{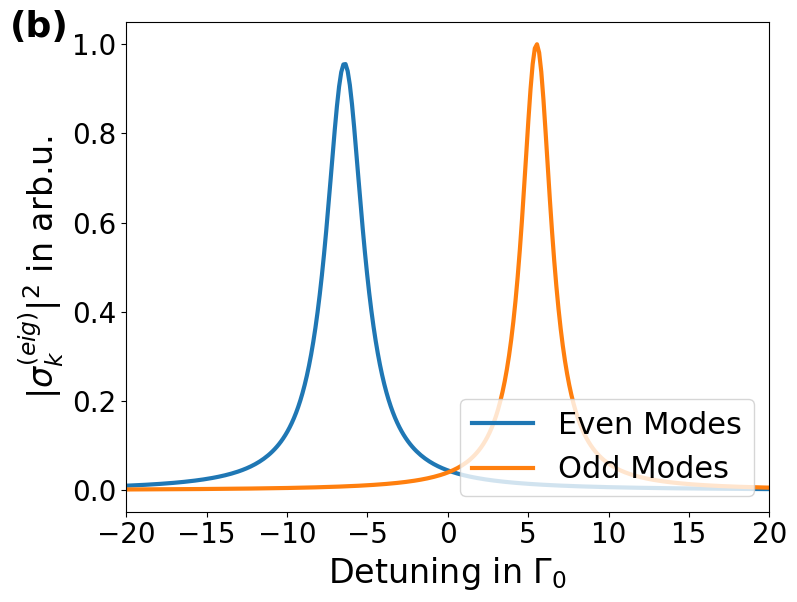}
    \includegraphics[width=0.31\linewidth]{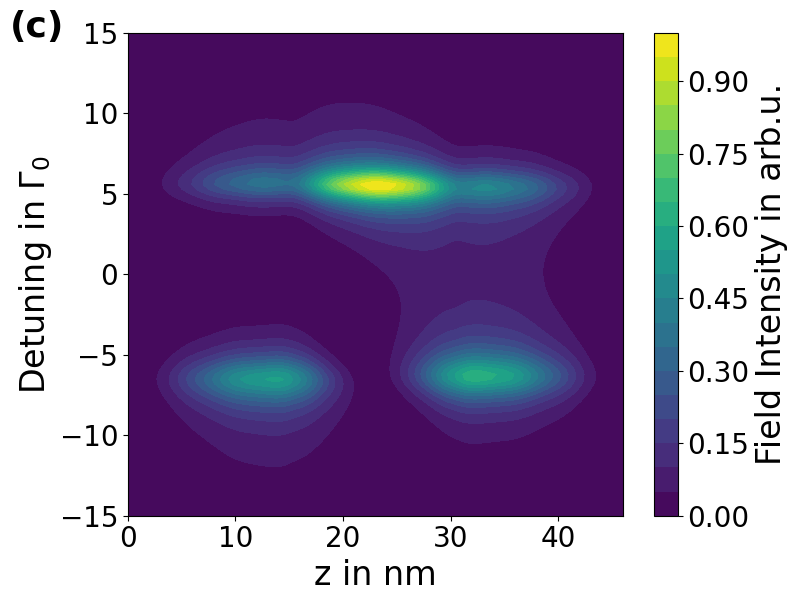}
    \caption{\label{1st_2nd_structure}(a) The first three supported double-leaky modes for a thin-film cavity containing two layers with embedded $^{57}\mathrm{Fe}$ nuclei (green shade area) considered in Sec.~\ref{subsec:1st_filter}. (b) The squared nuclear excitation amplitude for the bright states of the even modes (blue) and odd modes (orange) for a thin-film cavity with two symmetrically positioned nuclear layers. (c) Outgoing magnetic field intensity as a function of detuning and layer depth.}
\end{figure*}

Note that due to the absence of a substrate, the structure will only support so-called double-leaky modes. That means that they simultaneously radiate through the top and the bottom of the nanostructure. 
The first three supported modes for this structure are shown in Fig.~\ref{1st_2nd_structure} (a). Thereby, the resonant angles of these three modes read $\varphi_{1}=\SI{2.503}{mrad}$, $\varphi_{2}=\SI{2.986}{mrad}$ and $\varphi_{3}=\SI{3.582}{mrad}$. 

The goal is to tailor the nuclear dynamics such that the outgoing field can switch between the first and second modes depending on the detuning. Therefore, the driving field should mostly couple into the first two supported modes. For this purpose, we assume an off-resonant incidence angle for the incoming field which is right in-between the first two resonant angles, i.e. $\varphi_{\mathrm{in}}=\frac{\varphi_{1}+\varphi_{2}}{2}$. Furthermore, we placed the nuclear layers into the minimum of the third mode in order to minimize any potential coupling between the nuclei and this mode. Nevertheless, higher modes can still contribute to the nuclear dynamics, although their effect will decrease with higher mode index numbers. In order to account for these contributions, we include higher modes up to the 20th order in the numerical calculations.

The resulting nuclear excitation amplitudes of the eigenstates as functions of detuning are shown in Fig.~\ref{1st_2nd_structure} (b). 
The amplitudes of both eigenstates have the form of Lorentzians that are well separated in terms of detuning. Thereby, the bright state of the even modes is centered around a negative detuning of $\SI{-6.3}{\Gamma_{0}}$. On the other hand, the Lorentzian of the odd-numbered modes is situated at the positive detuning of $\SI{5.7}{\Gamma_{0}}$.
The magnetic field resulting from these eigenstates is measured at the end of the cavity and can be seen in Fig.~\ref{1st_2nd_structure} (c). The separation of the bright states is also recognizable in the emitted magnetic field. For negative detuning mostly the bright state of the even modes gets excited, where the contribution of the second mode is predominant. Therefore, the magnetic field has the shape of the second mode. For positive detuning where the bright state for the odd modes is dominant, the emitted field takes the form of the first mode. Thus, it is possible to control the mode in which the nuclear field couples via nuclear dynamics and detuning of the incoming driving field.\\
Note that although the cavity structure was chosen to be perfectly symmetric, the emitted nuclear field is not. The field intensity is stronger in the lower half of the cavity (higher $z$). Although the excitation amplitudes of both bright states are well separated, they still partially overlap, and so do the fields resulting from these states. The asymmetry in the overall field is thereby caused by the superposition of the symmetric first mode and the anti-symmetric second mode.

\begin{figure*}
    \centering
    \includegraphics[width=0.4\linewidth]{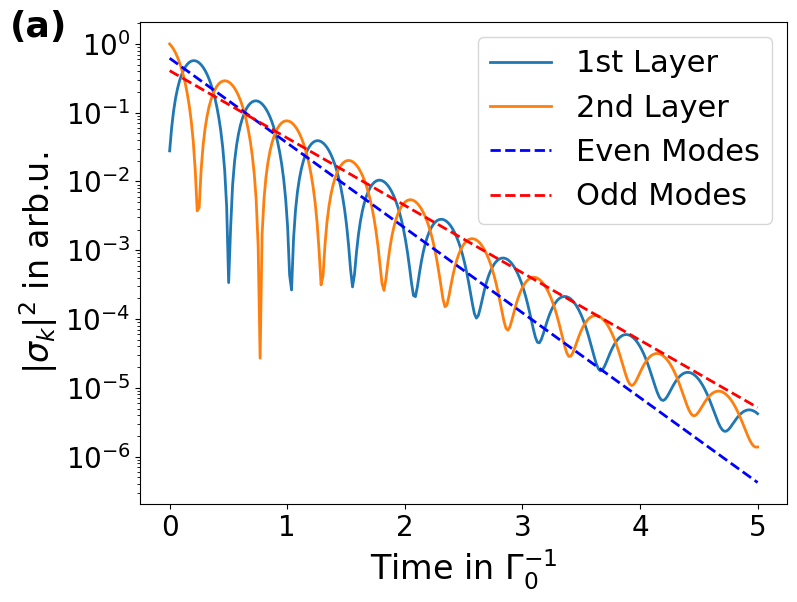}
    \includegraphics[width=0.4\linewidth]{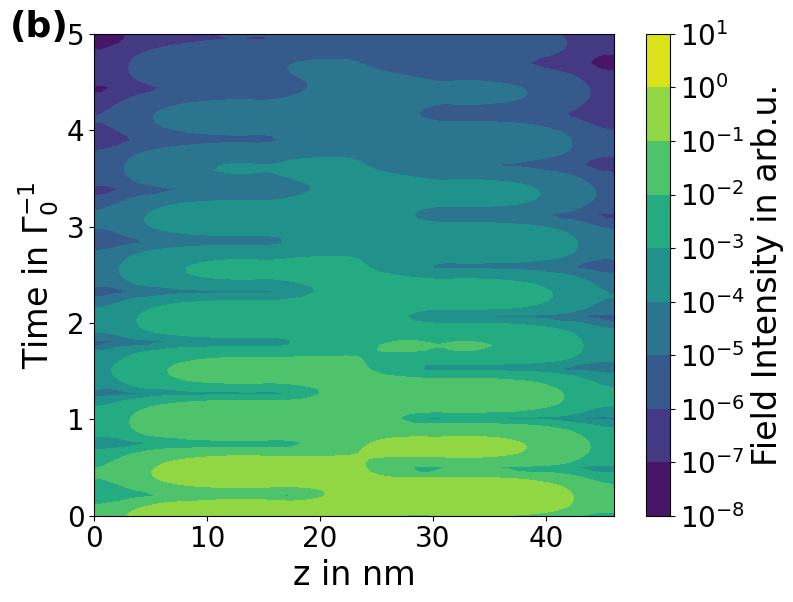}
    \caption{\label{1st_2nd_time}(a) The squared ratio of the nuclear excitation amplitude for the first (blue) and second (orange) nuclear layer for the thin-film cavity with two symmetrically positioned nuclear layers considered in  Sec.~\ref{subsec:1st_filter}. (b) Outgoing magnetic field intensity as a function of time and layer depth.}
\end{figure*}

Next, we take a look at how the nuclear dynamics evolves in time. For that, the nuclear excitation amplitude in terms of time is shown in Fig. \ref{1st_2nd_time} (a) on a logarithmic scale for both the eigenbasis and the nuclear layer basis. According to Eq. (\ref{nuc_exc_eig_time}) the eigenstates decay exponentially with time, where the decay rate is proportional to their respective eigenvalue. Initially, the excitation amplitude of the even modes is stronger but decays faster for higher times.\\
In addition to the temporal decay, the excitation amplitudes in the nuclear layer basis also show oscillations. There, the nuclear excitation is periodically exchanged between the first and second nuclear layers. For small times, these oscillations are the strongest, where the excitation amplitudes of the eigenstates are similar. For higher times where the difference between odd and even modes becomes higher, the oscillation between the nuclear layer becomes weaker. 
The resulting magnetic field as a function of time can be seen in Fig. \ref{1st_2nd_time} (b). There, the oscillations between both nuclear layers affect the shape of the measured field as well. The field periodically concentrates itself in either the upper or lower half of the cavity. This is caused by the superposition of the fields of the first and second modes. Depending on the time and the phase difference between the first and second modes, the first mode destructively interferes partially with either the upper or lower peak of the second mode. At the same time, it then constructively interferes with the other peak. Thus, for every given time, the field is mostly concentrated in one half of the cavity structure.

\subsubsection{Second-Third Mode Filter \label{subsec:2nd_filter}}
\begin{figure*}
\centering
    \includegraphics[width=0.31\linewidth]{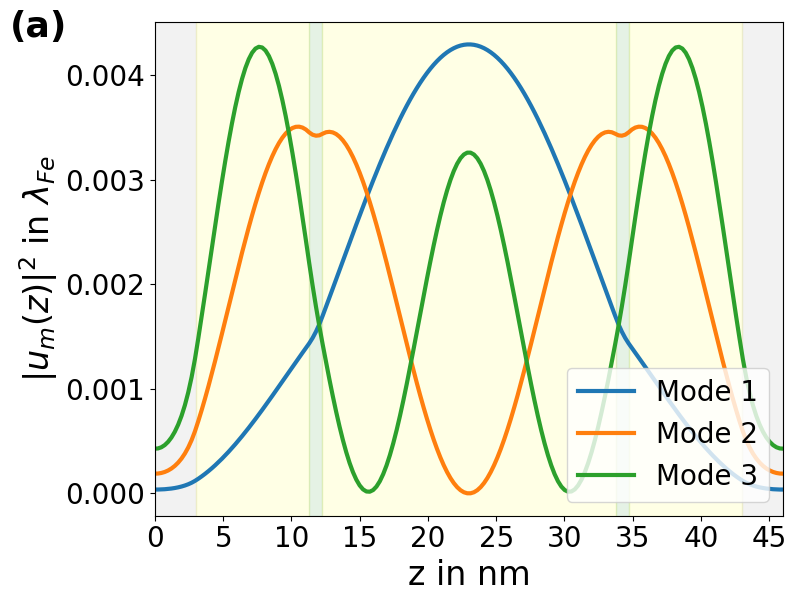}
    \includegraphics[width=0.31\linewidth]{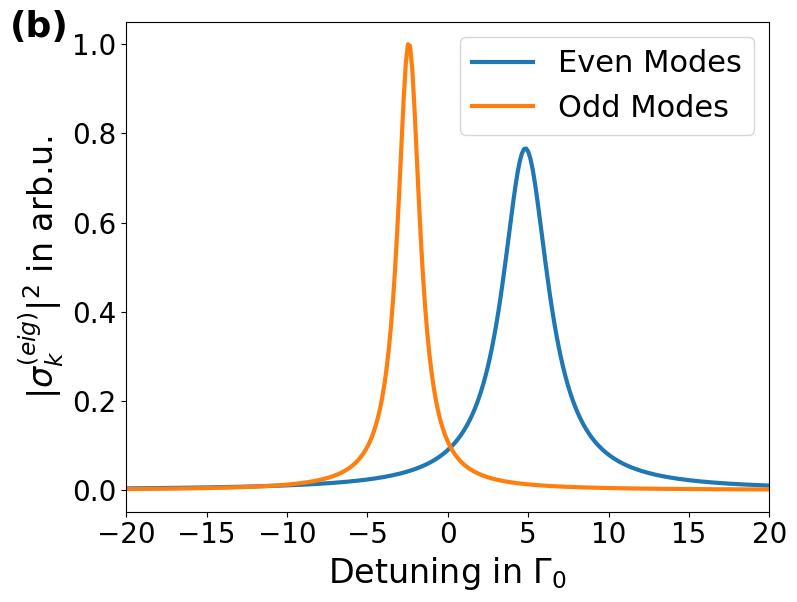}
    \includegraphics[width=0.31\linewidth]{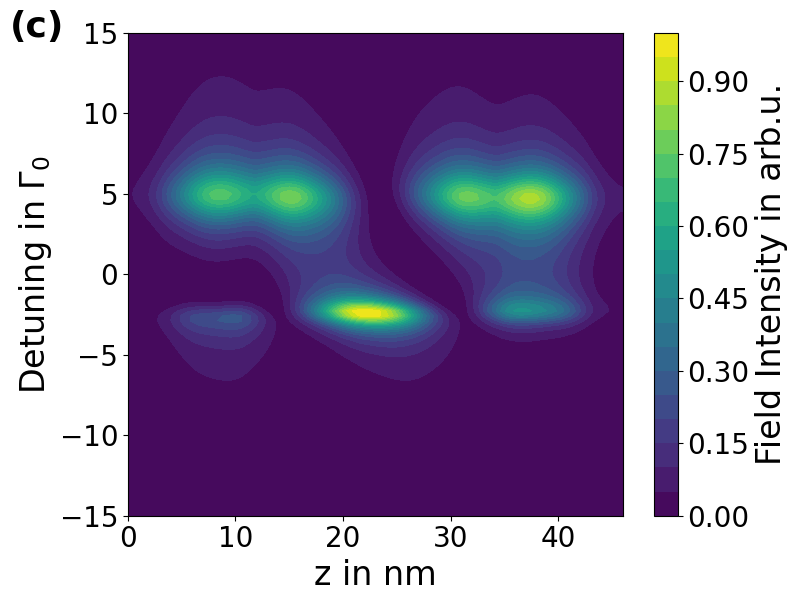}
    \caption{\label{2nd_3rd_structure}(a) The first three supported double-leaky modes for a thin-film nanostructure containing two layers with embedded $^{57}\mathrm{Fe}$ nuclei (green shade area) as  considered in Sec.~\ref{subsec:2nd_filter}. (b) The squared nuclear excitation amplitude for the bright states of the even modes (blue) and odd modes (orange) for a thin-film cavity with two symmetrically positioned nuclear layers. (c) Outgoing magnetic field intensity as a function of detuning and layer depth $z$.}
\end{figure*}

In this Section we consider  a second example in which the third mode also participates in the nuclear dynamics. We consider the same overall cavity structure as in the first example, but shift the position of the nuclear layers into the minimum of the fourth mode field to minimize its mode coupling. This leads to the layer setup ($\SI{3}{nm}$ Pt)/($\SI{8.25}{nm}$ $\mathrm{B_{4}C}$)/($\SI{1}{nm}$ $^{57}\mathrm{Fe}$)/($\SI{21.5}{nm}$ $\mathrm{B_{4}C}$)/($\SI{1}{nm}$ $^{57}\mathrm{Fe}$)/($\SI{8.25}{nm}$ $\mathrm{B_{4}C}$)/($\SI{3}{nm}$ Pt), where its first supported modes are shown in Fig. \ref{2nd_3rd_structure} (a). Note that for the sake of illustration clarity we have omitted the field of the 4th mode in the figure, although the layers are specifically positioned in its minima. In contrast to the first example, we drive the nuclear excitation at an incidence angle which is between the second and third resonant angles, i.e. $\varphi_{\mathrm{in}}=\frac{\varphi_{2}+\varphi{3}}{2}$.\\ 

The nuclear excitation amplitude of both bright states can be seen in Fig. \ref{2nd_3rd_structure} (b) as a function of detuning. For both eigenstates, the excitation amplitude has the forms of separated Lorentzians, as was the case in the first example. However, the separation is smaller in this system due to the placement of the nuclear layers, which results in weaker mode coupling and therefore, smaller eigenenergies. 
Furthermore, the bright states swap their position with regard to the detuning in comparison to the first example. The eigenstate for the odd modes is now centered at a negative detuning, whereas the bright state for the even modes has a positive detuning. This is caused by the way the incidence angle influences the inter-layer coupling matrices for each mode and thus the eigenenergies. 


Looking at Eq. (\ref{intsol}), it is clear that the coupling strength will have opposite signs depending on whether the incidence angle is larger or smaller than the resonance angle. In both examples, the second mode is the closest even mode to the chosen incidence angle and thus the most dominant for the eigenstate. However, in the first example the incidence angle is smaller than the relevant resonant angle, while in the second example it is larger. Therefore, the coupling strength and the real part of the eigenenergy will have different signs in both examples, which explains the swapped position of the eigenstates with regard to the detuning. 

\begin{figure*}
    \centering
    \includegraphics[width=0.4\linewidth]{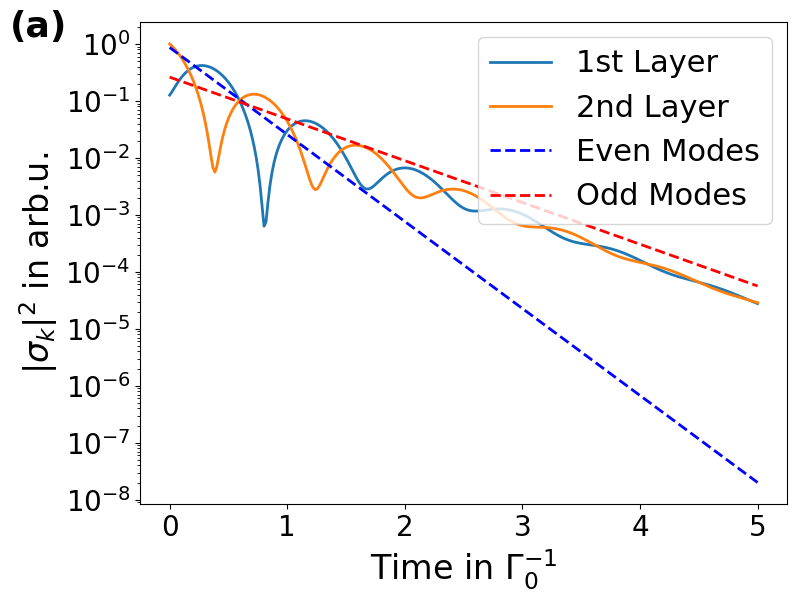}
    \includegraphics[width=0.4\linewidth]{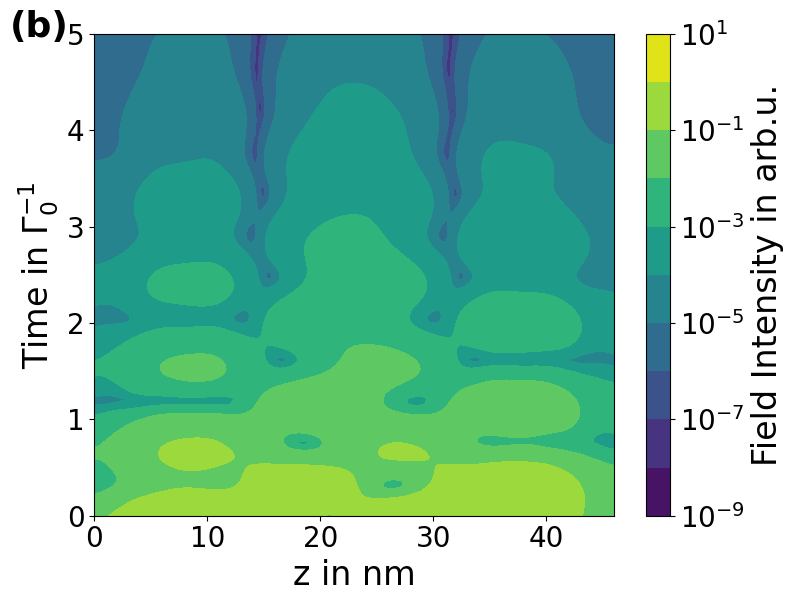}
    \caption{\label{2nd_3rd_time}(a) The squared ratio of the nuclear excitation amplitude for the first (blue) and second (orange) nuclear layer for the thin-film nanostructure with two symmetrically positioned nuclear layers  considered in Sec.~\ref{subsec:2nd_filter}. (b) Outgoing magnetic field intensity as a function of time and layer depth $z$.}
\end{figure*}

The outgoing magnetic field in terms of detuning and layer depth $z$ is shown in Fig. \ref{2nd_3rd_structure} (c). As expected, the outgoing field takes the form of the second mode for positive detuning. Note that the peaks of the second-mode field are split since the nuclear layers are positioned close to the maximums. The same effect can also be seen in Fig. \ref{2nd_3rd_structure} (a). For negative detuning where the bright state for the odd modes is dominant, the magnetic field consists of a strong center peak flanked by two weaker peaks. This results from the interference of the first and third modes. Although the incidence angle was chosen to favor the third mode, the incoming field can still significantly couple into the first mode. Furthermore, we positioned the nuclear layers in such a way as to minimize the effect of the fourth mode for the even-mode case. However, since the first mode has no minimum, we cannot minimize its coupling via the layer position. So instead of a single mode field like for positive detuning, there is a superposition between two odd modes.\\
The temporal behavior of the bright states can be seen in Fig. \ref{2nd_3rd_time} (a). Thereby, the eigenstate of the even modes decays significantly faster with time than that of the odd modes. This was already the case in the first example; however, in this second example the eigenstate decays so fast that it becomes negligible for longer times. This also influences the nuclear excitation amplitudes of the nuclear layers. For small times, where the amplitudes of the bright states are still similar, there are oscillations between the first and second nuclear layers. When the eigenstate of the even modes becomes insignificant for larger (longer) times, these oscillations become increasingly weaker, and the amplitudes of the nuclear layers converge to a single line which is parallel to the amplitude of the odd-modes bright state. 
The same behavior is also shown by the outgoing magnetic field presented in Fig. \ref{2nd_3rd_structure} (b). Initially, when the even-mode eigenstate is still stronger than the odd modes, the magnetic field takes the form of the second mode. Once both eigenstates are comparable in strength, the outgoing field consists of the superposition of the odd- and even-mode fields. For higher times where the even-mode bright state is negligible, only the odd-mode fields remain, which have the same form as in Fig. \ref{2nd_3rd_time} (c).

\section{Asymmetrical Structure: Electromagnetically-Induced Transparency \label{sec:asym}}
\begin{figure*}
    \centering
    \includegraphics[width=0.40\linewidth]{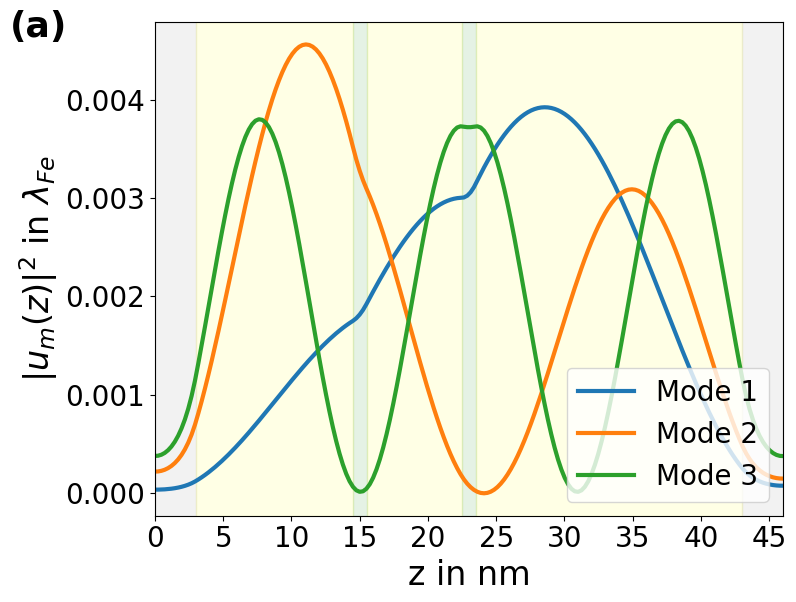}
    \includegraphics[width=0.40\linewidth]{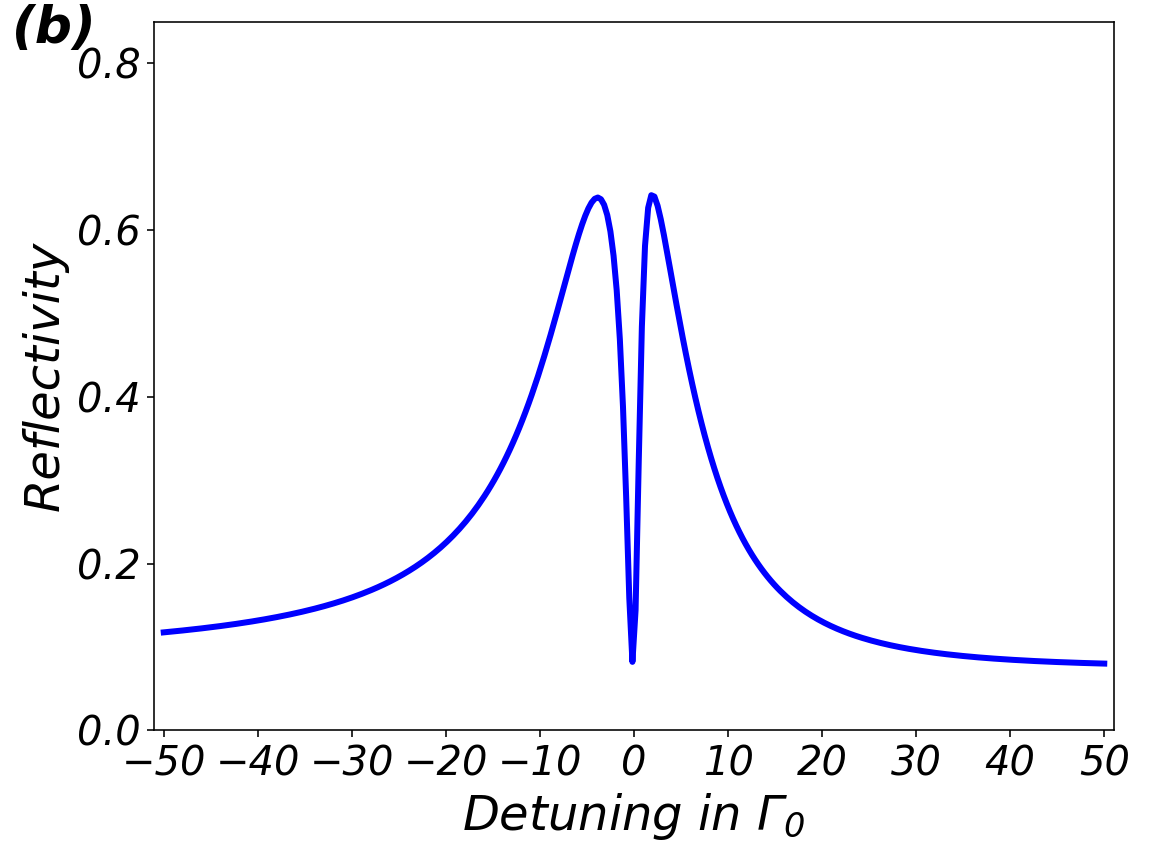}
    \caption{\label{EIT_structure}(a) The first three supported double-leaky modes for the thin-film nanostructure containing two layers with embedded $^{57}\mathrm{Fe}$ nuclei (green shade area) considered in Sec.~\ref{sec:asym}. (b) The corresponding grazing-incidence reflectivity as a function of detuning showing the EIT dip at zero detuning.}
\end{figure*}
So far, we have investigated the special case of a nanostructure with two embedded nuclear layers which were placed symmetrically with regard to the mode fields. This symmetry ensured that the solutions for the excitation amplitude and outgoing magnetic field can be expressed analytically. 
Here, we present an example of a general case in which the two nuclear layers are positioned asymmetrically. In this case, no analytical expression for the magnetic field exists and  results are obtained numerically. 
We consider an already well-known type of structure from grazing-incidence reflectivity which has been used to demonstrate  EIT \cite{emtransparency}.

For an EIT system, the first nuclear layer is placed inside a minimum of the field intensity (node) of a chosen mode, while the second layer is positioned in a maximum (antinode). We implement the usual configuration in which the layers are situated in the first minimum and second maximum of the third mode.
This leads to the layer setup ($\SI{3}{nm}$ Pt)/($\SI{11.5}{nm}$ $\mathrm{B_{4}C}$)/($\SI{1}{nm}$ $^{57}\mathrm{Fe}$)/($\SI{7}{nm}$ $\mathrm{B_{4}C}$)/($\SI{1}{nm}$ $^{57}\mathrm{Fe}$)/($\SI{19.5}{nm}$ $\mathrm{B_{4}C}$)/($\SI{3}{nm}$ Pt) where the structure and the first three guided modes are presented in Fig. \ref{EIT_structure} (a). Note that due to the positioning of the iron layers, most supported modes of the structure are no longer symmetric.

To ensure the correct implementation of the EIT setup, we first evaluate the grazing-incidence reflectivity of the system. The resulting reflectivity curve as a function of detuning is shown in Fig. \ref{EIT_structure} (b), where we set the incidence angle of the driving field to the resonance angle of the third mode, i.e. $\varphi_{\mathrm{in}}=\SI{3.64}{mrad}$. 
The subradiant nuclei inside the node and the superradiant nuclei inside the antinode of the cavity field correspond to the excited states in the $\Lambda$  three-level scheme of a generic quantum optical EIT system. Thus, the subradiant state acts as the quasi metastable state of the traditional EIT configuration. The coupling between the nuclear states mediated by the mode fields causes quantum interference which then results in the well-known transparency window around the exact resonance frequency of the nuclear transition. This narrow window can be seen in the form of a sharp dip in the reflectivity curve at around zero detuning in Fig. \ref{EIT_structure} (b).

\begin{figure*}
    \centering\includegraphics[width=0.4\linewidth]{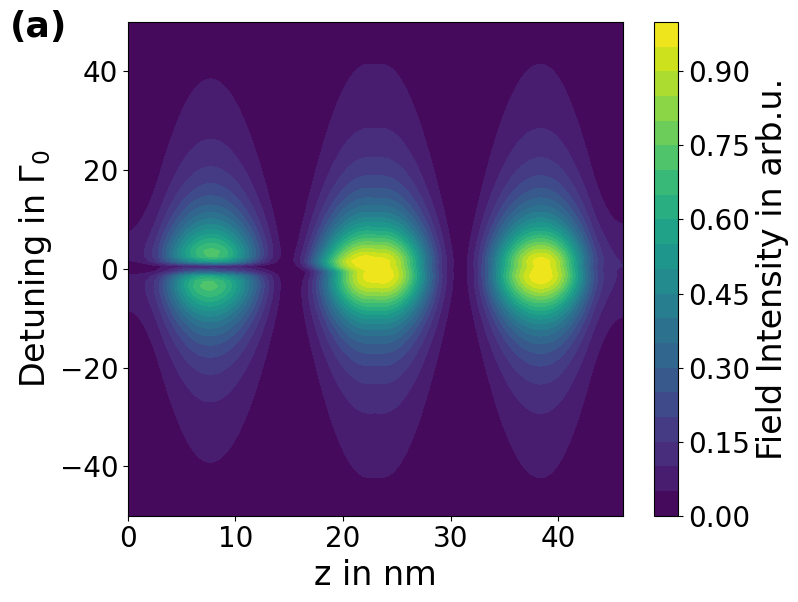}
    \includegraphics[width=0.4\linewidth]{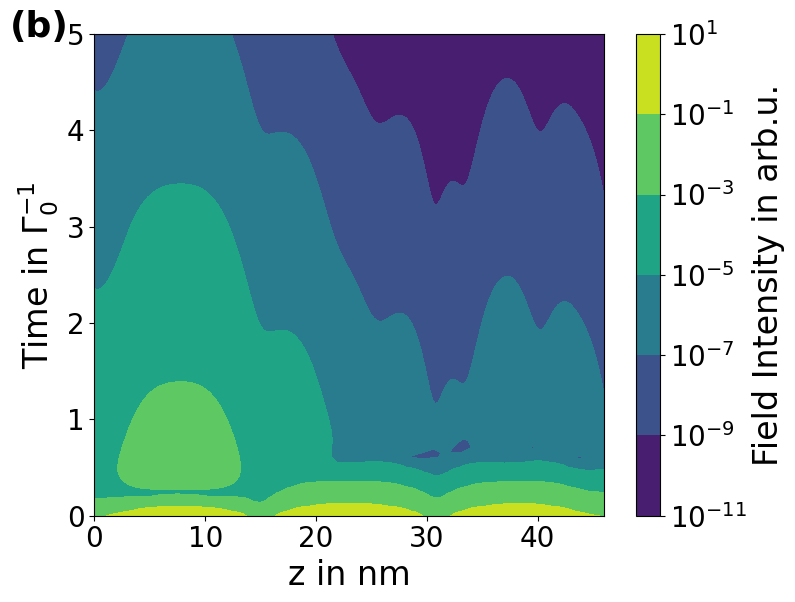}
    \caption{\label{EIT_time}(a) Outgoing magnetic field intensity as a function of detuning and layer depth for a thin-film cavity with two embedded nuclear layers in the EIT setup. (b) Outgoing magnetic field intensity as a function of time and layer depth.}
\end{figure*}

After presenting the EIT properties of the system in grazing-incidence reflectivity, we investigate the response of the structure in the RBC geometry. The outgoing magnetic field at the end of the nanostructure is calculated numerically. The result is shown as a function of detuning in Fig. \ref{EIT_time} (a).
Since we illuminate the sample at exactly the resonance angle of the third mode, the overall shape of the outgoing field is  determined by that mode, which delimitates three spatial intervals in the $z$ direction in between the minima at approx. 15 and 31 nm. As had been the case in the reflectivity curve, a feature is visible  in the intensity of the outgoing field for zero detuning, resembling the EIT transparency window. However, this feature is not constant across the entire profile of the outgoing field. 
 It mostly affects the uppermost interval, with only small changes to the middle and lowermost intervals. To explain this phenomenon, we need to discuss the occurrence of multi-mode effects in this system. Although we have only discussed the third mode so far with regard to the EIT configuration and layer setup, this system is by no means a single-mode structure. The third mode is the most dominant mode since we drive the system at its resonant angle, but other modes are  present and  affect the dynamics of the system.

In fact, the observed dip in the  field intensity is the result of such multi-mode effects. We have checked numerically that if we would treat this system as a pure single-mode case and only consider the third mode, the discussed feature of the EIT system would completely disappear. The outgoing field would then only have the form of the third mode without any additional features. Therefore, one has to treat every system as a multi-mode structure even when driving at the exact resonance angle of a specific mode. This was already discussed for the standard grazing-incidence geometry in Ref.~\cite{Lentrodt2023}.
While the presence of multiple modes causes the intensity dip, the shape of those modes affects the way the dip manifests itself in the outgoing field.

For the case of our EIT structure, most modes except for the third are highly asymmetric due to the presence of the embedded nuclear layers, as can be seen in Fig. \ref{EIT_structure} (a). Due to this asymmetry, the EIT dip only occurs in the uppermost spatial interval of the outgoing field, with $z<15$~nm while the two other intervals are barely impacted.
Note that there are several possible configurations of the nuclear layers that implement an EIT setup based on the positioning of the layers with respect with the third waveguide mode. 
Besides the configuration presented in this example, there are two other possible thin-film structure configurations  positioning the embedded layers of Mössbauer nuclei in the  first minimum and third maximum or in the  second minimum and third maximum, respectively. All three configurations will lead to identical grazing-incidence reflectivity curves since the choice of configuration does not affect the nuclear dynamics. However, the positioning of the nuclear layers will alter the shape of the mode fields significantly. This leads to different space-resolved response in the $z$ direction. In particular, the EIT dip can become visible also in other spatial  intervals. Thus, in contrast to grazing-incidence reflectivity, the RBC geometry can  distinguish between the different nuclear-layer setups used for the implementation.

The time evolution of the nuclear dynamics behaves as expected from an EIT system. Initially, nuclei in the second $^{57}$Fe layer situated in the maximum of the driving field are excited.  This excitation can be  transferred to the first nuclear layer via the inter-layer coupling. Since the first nuclear layer acts as the quasi-metastable state in EIT, it will retain the nuclear excitation, which will then slowly decay over time. The calculated time- and space-resolved outgoing field  is shown in Fig. \ref{EIT_time} (b). For short times, a fast decaying field which preserves the spatial pattern of the third mode can be observed. This field results from the initial excitation and fast decay of the second nuclear layer, which occurs via the third guided mode. For longer times, the pattern changes, as the field is emitted mostly by the slow-decaying excited state of the first nuclear layer. The nuclear decay in this layer involves also the other modes and in particular the second and fourth guided modes, which produce the asymmetry in the later outgoing field.


\section{Conclusions \label{sec:concl}}
In this work we have extended the recently developed RBC formalism to an arbitrary number of nuclear layers and guided modes. A few particular cases can be investigated analytically. 
We have presented the analytical example of a two-layer, multi-mode system with symmetric positioning of the embedded nuclear layers. For both odd- and even-numbered modes, a bright state can be driven, depending on the field detuning. 
At the right incidence angles, this effectively creats a mode switch for the outgoing magnetic field based on the nuclear dynamics of the system.

On the example of an asymmetric nanostructure  which needs a full numerical treatment we have investigated RBC for the setup that was used in grazing incidence to observe EIT in the x-ray regime. We have shown that the expected EIT intensity dip is observable also in RBC, although its shape is highly dependent on the chosen layer configuration. The RBC field spectra convey more detailed information than grazing incidence reflectivities.  Our results demonstrate that a multi-mode approach is necessary for multi-layer structures even when the system is driven at a resonance angle. 

The generalized formalism and the discussed examples are starting points for further studies towards new mechanisms for x-ray quantum control. A possible scenario would be to combine RBC with topological x-ray cavities as presented in Ref. \cite{Zimmermann2025}. Localized edge states  can be excited in specially designed nanostructures with several layers of Mössbauer nuclei (Ref.~\cite{Zimmermann2025} considered ten $^{57}$Fe layers). The position-sensitive detection enabled by RBC could be used to  directly observing the localization of the edge states in the setup investigated in Ref.~\cite{Zimmermann2025}. Further interplay between topological localization and mode switching can be explored by tailored design in multi-mode and multi-layered nanostructures. This will be the subject of future work. 

\acknowledgments
This research is funded by dtec.bw – Digitalization and Technology Research Center of the Bundeswehr. dtec.bw is funded by the European Union – NextGenerationEU.
This work is also supported by
the German Science Foundation (Deutsche Forschungsgemeinschaft, DFG) in
the framework of the Cluster of Excellence on Complexity, Topology and Dynamics
in Quantum Matter ct.qmat (EXC 2147, Project No.
390858490). AP gratefully acknowledges the Heisenberg Program of the
DFG  (Project No.~435041839).

\bibliography{references_test}
\end{document}